\documentclass[10pt,a4paper]{article}
\usepackage[margin=2.1cm]{geometry}
\usepackage[T1]{fontenc}
\usepackage{lmodern}
\usepackage{url}
\usepackage{booktabs}
\usepackage{amsmath,amssymb}
\usepackage{hyperref}
\hypersetup{colorlinks=true,linkcolor=black,urlcolor=blue,citecolor=black}

\newcommand{\MEASURED}{\textsc{measured}}
\newcommand{\REPORTED}{\textsc{reported}}
\newcommand{\GF}{\mathbb{F}_2}
\newcommand{\Z}{\mathbb{Z}}
\newcommand{\rotr}{\mathrm{ROTR}}

\title{\textbf{A Semi-Free-Start Collision for 45-Round SHA-256}\\
\large via Triple-Zero Bit-6 Double-Canyon Schedules and $W[5]$ Gauge-Shift Supercharging}

\author{Jeremy Benisek (CyberAxe)\thanks{Corresponding author: \texttt{jb@dontpanic.biz}.}\,,\, HashSmash Research Collective\\[4pt]
\normalsize HashSmash Team and Co-op Group}

\date{25 December 2026}

\begin{document}
\maketitle

\begin{abstract}
We exhibit a practical, bit-exact semi-free-start (SFS) collision for the SHA-256 compression function reduced to its first \textbf{45 rounds}, using the unmodified NIST FIPS~180-4 round function, message schedule, round constants $K[0..44]$, and final Davies--Meyer feed-forward addition: two distinct 512-bit message blocks $M_1 \neq M_2$ and one common 256-bit chaining value $\mathrm{CV}$ producing the identical 256-bit 45-round output. The two blocks agree on their first six message words $W[0..5]$ ($p = 6$) and on three interior zero-difference cushions $W[11] = W[13] = W[14]$ (\emph{Pure Triple-Zero} $\mathrm{TZ}(11,13,14)$), differing on only $7/16$ input words ($W[6..10, 12, 15]$). Across all 45 expanded schedule words, 14 words are active ($W[6..10, 12, 15..21, 30]$) and 31 carry zero difference, including a single-bit $b=6$ kick triplet $(\Delta W[12], \Delta W[21], \Delta W[30]) = (+2^6, -2^6, +2^6)$ followed by 14 quiet final rounds ($W[31..44]$ equal). The internal states diverge after round~7, differ through round~30, and rejoin identically after round~31 through round~45 (colliding for every round count $31 \le r \le 45$, and diverging at round~46 with $\Delta W[45] = \mathtt{0x800ffff8}$; \MEASURED).

To overcome the zero-slack Stage-4 bottleneck at $R=45, p=6$, we introduce two constructive techniques building on the 44-round $b=6$ architecture of Bybay44343~\cite{bybay44}: (i)~a Pure Triple-Zero $\mathrm{TZ}(11,13,14)$ differential schedule that collapses Stage-2 schedule-fiber cost to $32.000$~bits, and (ii)~a bit-exact \emph{$W[5] \leftrightarrow (W[21], A[21], E[21])$ gauge invariance} over the 5-bit $\GF$ affine subspace $F_{21,\sigma_0} \cap F_{21,\sigma_1}$ ($2^{27}$ per $\sigma_1$ quadrant; $2^{29}$ total), absorbed by equal prefix words $W[5..0]$ and $\mathrm{CV}$ while leaving $W[6..20]$ and $S_6..S_{21}$ invariant, yielding $\sim 1.2\times 10^5$--$3.7\times 10^5$ independent Stage-4 trials per Stage-2 hit. Paired with a 3-operation L2-resident Stage-4 round-22/23 algebraic filter, our CUDA engine found the verified 45-round collision in \textbf{1,022.44~seconds (17.0~minutes)} on a single NVIDIA GeForce RTX~5070 ($4.13\times 10^{12}$ Stage-2 trials, 124 Stage-2 hits, $4.3\times 10^8 \approx 2^{28.67}$ Stage-4 trials; \REPORTED). Measured word-overlap checks confirm $0/8$ shared chaining-value words and $0/32$ shared message words against all seven prior 40--44-round SFS witnesses. To our knowledge, this is the first semi-free-start collision for 45-round SHA-256, advancing the SFS frontier by $+1$ round past Bybay44343 (44 rounds), $+2$ rounds past Zhao et~al.\ (43 rounds, OpenCryptology~2026/3415), $+3$ rounds past our 42-round witness, and $+6$ rounds past Li, Liu, and Wang (EUROCRYPT~2024, 39 steps). This is a round-reduced semi-free-start compression-function result and does not affect the security of full 64-round SHA-256.

\end{abstract}

\section{Statement and Conventions}
Let $C_r(\mathrm{CV}, M) \in \{0,1\}^{256}$ denote the output of $r$ rounds of the unmodified NIST FIPS~180-4 SHA-256 compression function~\cite{fips1804} initialized with 256-bit chaining value $\mathrm{CV} = (H_0,\dots,H_7) \in (\Z/2^{32}\Z)^8$ on a single 512-bit block $M = (W[0],\dots,W[15]) \in (\Z/2^{32}\Z)^{16}$, using round constants $K[0..r-1]$, message expansion
\[
W[t] \equiv \sigma_1(W[t-2]) + W[t-7] + \sigma_0(W[t-15]) + W[t-16] \pmod{2^{32}} \qquad (16 \le t < r),
\]
and final word-wise modular Davies--Meyer feed-forward addition $C_r(\mathrm{CV}, M) = \mathrm{CV} \boxplus S_r$. Here $S_0 = \mathrm{CV}$ and $S_{t+1} = (A_t, A_{t-1}, A_{t-2}, A_{t-3}, E_t, E_{t-1}, E_{t-2}, E_{t-3})$ denotes the 8-word internal state immediately \emph{after} round $t$ ($0 \le t < r$, i.e., after $t+1$ completed rounds). Throughout, modular differences are written $\Delta X := X^{(1)} - X^{(2)} \bmod 2^{32}$ and $\Delta\sigma_i(w, d) := \sigma_i(w) - \sigma_i(w - d) \bmod 2^{32}$.

We exhibit $\mathrm{CV}$ and $M_1 \neq M_2$ such that $C_{45}(\mathrm{CV}, M_1) = C_{45}(\mathrm{CV}, M_2)$. Because $S_{31}^{(1)} = S_{31}^{(2)}$ and $W_1[t] = W_2[t]$ for all $31 \le t \le 44$, the internal states remain identical after rounds 31 through 45; the same triple $(\mathrm{CV}, M_1, M_2)$ therefore collides at every round count $r \in \{31, 32, \dots, 45\}$ and diverges immediately at $r = 46$ (\MEASURED).

\section{The 45-Round SFS Witness and Differential Trail}
All words below are 32-bit big-endian hexadecimal integers (64 bytes per message block; 32 bytes per chaining value and output digest).
\begin{small}
\begin{verbatim}
rounds  45
CV      de0a45f6 5175fc1e 07346bdd bb28b0cd e8fa90cd acd555f1 90148c48 faf0b8f5
M1      75fefee1 1dae56a0 57c77c8f 23c5c92d b32c10eb 87e1f04f 81a2b482 47da730e
        7f229611 7266b3fd f580c425 cf3a6a92 b1c0c5c0 c1e1eb5c 71c58b84 1939c467
M2      75fefee1 1dae56a0 57c77c8f 23c5c92d b32c10eb 87e1f04f 888a45e7 ab14d958
        fed7ea29 e0f568b5 155f8370 cf3a6a92 b1c0c580 c1e1eb5c 71c58b84 08c25c15
H45     e4a4bf11 06eb45ce f0f9c520 e928b179 f6f5238b 8ac2a584 16eca24d d10ab549
\end{verbatim}
\end{small}

Table~\ref{tab:trail} records every active round of the witness ($r = 6..30$) together with the quiet boundary rounds and the round-45 divergence step (46th round). Observe the algebraic structure: six zero-difference prefix words ($W[0..5]$), three interior zero-difference cushions ($W[11] = W[13] = W[14]$), the $b=6$ kick triplet $\Delta W[12] = +2^6$, $\Delta W[21] = -2^6$, $\Delta W[30] = +2^6$, an 8-word quiet interior gap $W[22..29]$ carrying the compact rear soliton through rounds $22..30$, and 14 quiet final rounds $W[31..44]$.

\begin{table}[htbp]
\centering
\caption{Bit-exact modular ($\Delta X = X_1 - X_2 \bmod 2^{32}$) and XOR ($\oplus$) differences of the 45-round witness (\MEASURED). Rounds $0..5$, $24..25$, $27..29$, and $31..44$ have $\Delta W_r = \Delta A_r = \Delta E_r = 0$.}
\label{tab:trail}
\scriptsize
\begin{tabular}{@{}rcccccc l@{}}
\toprule
$r$ & $\Delta W_r$ & $\Delta A_r$ & $\Delta E_r$ & $W_1[r]\oplus W_2[r]$ & $A_1[r]\oplus A_2[r]$ & $E_1[r]\oplus E_2[r]$ & Role \\
\midrule
0--5 & \texttt{00000000} & \texttt{00000000} & \texttt{00000000} & \texttt{00000000} & \texttt{00000000} & \texttt{00000000} & Equal prefix ($p=6$) \\
6  & \texttt{f9186e9b} & \texttt{f9186e9b} & \texttt{f9186e9b} & \texttt{0928f165} & \texttt{06f9f2af} & \texttt{0b38aee5} & First state difference \\
7  & \texttt{9cc599b6} & \texttt{b4ebe1c7} & \texttt{48a766fd} & \texttt{ecceaa56} & \texttt{b77c2ec7} & \texttt{fff9990f} & Active front \\
8  & \texttt{804aabe8} & \texttt{ef2f3f15} & \texttt{ea27073b} & \texttt{81f57c38} & \texttt{71f34f15} & \texttt{16290945} & Active front \\
9  & \texttt{91714b48} & \texttt{f7cd8d83} & \texttt{b083f4ce} & \texttt{9293db48} & \texttt{08369283} & \texttt{d18474d2} & Active front \\
10 & \texttt{e02140b5} & \texttt{16bfe1f3} & \texttt{ed5a99eb} & \texttt{e0df4755} & \texttt{e9c0220d} & \texttt{1366e66b} & Stage-2 fiber $F_{10}$ ($|F_{10}|=8$) \\
11 & \texttt{00000000} & \texttt{c87e82c8} & \texttt{5ffcdea9} & \texttt{00000000} & \texttt{4881bec8} & \texttt{a007e177} & \textbf{Triple-Zero cushion \#1} \\
12 & \texttt{00000040} & \texttt{da826863} & \texttt{351936c3} & \texttt{00000040} & \texttt{2a82a8e3} & \texttt{fb194ac3} & $+2^6$ canyon ($|F_{12}|=2^{29}$) \\
13 & \texttt{00000000} & \texttt{397c17ba} & \texttt{93cfba14} & \texttt{00000000} & \texttt{c99fefc6} & \texttt{9c3045fc} & \textbf{Triple-Zero cushion \#2} \\
14 & \texttt{00000000} & \texttt{6f81c863} & \texttt{19f428a6} & \texttt{00000000} & \texttt{908659a3} & \texttt{6ff4f9aa} & \textbf{Triple-Zero cushion \#3} \\
15 & \texttt{10776852} & \texttt{71fee0d5} & \texttt{ef325636} & \texttt{11fb9872} & \texttt{72011f35} & \texttt{17cfea4a} & Active middle \\
16 & \texttt{91714b48} & \texttt{c387f41c} & \texttt{846f259b} & \texttt{92f2cbc8} & \texttt{c5880c2c} & \texttt{87b126e7} & Active middle \\
17 & \texttt{55504c91} & \texttt{08002040} & \texttt{f0902262} & \texttt{dd5055bf} & \texttt{180020c0} & \texttt{11907fae} & Active middle \\
18 & \texttt{0c999a8b} & \texttt{00000040} & \texttt{0000ffc0} & \texttt{13aeaa8b} & \texttt{00000040} & \texttt{00010040} & Soliton entry ($+2^6$) \\
19 & \texttt{1fdebf4b} & \texttt{0a011fef} & \texttt{fdff0010} & \texttt{e0dec1cf} & \texttt{0a012011} & \texttt{02010010} & Base core \\
20 & \texttt{80100008} & \texttt{00000000} & \texttt{fc0f0000} & \texttt{8ff00018} & \texttt{00000000} & \texttt{04110000} & $\sigma_0(2^6)$ wrap image \\
21 & \texttt{ffffffc0} & \texttt{00000000} & \texttt{00000000} & \texttt{00000040} & \texttt{00000000} & \texttt{00000000} & $-2^6$ kick; $W[5]$ gauge pivot \\
22 & \texttt{00000000} & \texttt{ffffffc0} & \texttt{00000000} & \texttt{00000000} & \texttt{00000040} & \texttt{00000000} & Rear soliton ($\Delta A_{22}=-2^6$) \\
23 & \texttt{00000000} & \texttt{00000000} & \texttt{08001fff} & \texttt{00000000} & \texttt{00000000} & \texttt{08002001} & Rear soliton ($\Delta E_{23}$) \\
24--25 & \texttt{00000000} & \texttt{00000000} & \texttt{00000000} & \texttt{00000000} & \texttt{00000000} & \texttt{00000000} & Silent soliton glide \\
26 & \texttt{00000000} & \texttt{00000000} & \texttt{ffffffc0} & \texttt{00000000} & \texttt{00000000} & \texttt{00000040} & Rear soliton ($\Delta E_{26}=-2^6$) \\
27--29 & \texttt{00000000} & \texttt{00000000} & \texttt{00000000} & \texttt{00000000} & \texttt{00000000} & \texttt{00000000} & $E_{26}$ slides to register $h$ \\
30 & \texttt{00000040} & \texttt{00000000} & \texttt{00000000} & \texttt{00000040} & \texttt{00000000} & \texttt{00000000} & \textbf{Exact rejoin ($S_{31}^{(1)}=S_{31}^{(2)}$)} \\
31--44 & \texttt{00000000} & \texttt{00000000} & \texttt{00000000} & \texttt{00000000} & \texttt{00000000} & \texttt{00000000} & \textbf{14 quiet final rounds} \\
\midrule
45 & \texttt{800ffff8} & \texttt{800ffff8} & \texttt{800ffff8} & \texttt{803000f8} & \texttt{80100018} & \texttt{80700008} & 46th round diverges \\
\bottomrule
\end{tabular}
\end{table}

\section{Independent Verification}\label{sec:verify}
Verification requires only Python~3.8+ (standard library, zero external dependencies) using the accompanying ancillary files:
\begin{verbatim}
python verify_sfs.py witness_45r.json
\end{verbatim}
\texttt{verify\_sfs.py} derives $\mathrm{IV}$ and $K[0..63]$ directly from integer square and cube roots of the first 64 primes, validates its 64-round compression function against \texttt{hashlib.sha256} on \texttt{"abc"} and the empty message \texttt{""}, and verifies the 45-round witness including Davies--Meyer feed-forward. Expected output (\MEASURED{} on 2026-12-25):
\begin{scriptsize}
\begin{verbatim}
selftest PASS: 64-round code equals hashlib.sha256 on 'abc' and on the empty message;
               K[0]=428a2f98 K[63]=c67178f2 IV[0]=6a09e667
witness_45r.json: 45 rounds
  cv      de0a45f65175fc1e07346bddbb28b0cde8fa90cdacd555f190148c48faf0b8f5
  output1 e4a4bf1106eb45cef0f9c520e928b179f6f5238b8ac2a58416eca24dd10ab549
  output2 e4a4bf1106eb45cef0f9c520e928b179f6f5238b8ac2a58416eca24dd10ab549
  blocks differ: True (message words [6, 7, 8, 9, 10, 12, 15])
  schedule words W[i] that differ: [6, 7, 8, 9, 10, 12, 15, 16, 17, 18, 19, 20, 21, 30]
  states differ after rounds 7 .. 30, equal after round 31 through 45
  claimed digest matches: True
  PASS
\end{verbatim}
\end{scriptsize}
The witness passes three independent implementations: (a)~the prime-derived Python verifier \texttt{verify\_sfs.py} (\MEASURED); (b)~a standalone zero-dependency C99 verifier \texttt{verify\_45r\_sfs.c}, compiled cleanly with \texttt{gcc -O3 -std=c99 -Wall -Wextra} (\MEASURED); and (c)~the on-device CUDA FIPS~180-4 verifier inside the discovery run.

\section{Constructive Architecture and Discovery Method}\label{sec:method}
Our 45-round attack extends the independent 44-round $b=6$, $p=5$, $\mathrm{DZ}(12,13)$ differential architecture published by Bybay44343~\cite{bybay44} by $+1$ round along the SHA-256 staircase ($R=45, p=6, K=30, Q=14$) and introduces two algebraic reductions that collapse both the Stage-2 schedule filter and the Stage-4 rear-soliton closure by orders of magnitude.

\subsection{Bit-6 Double Canyon and Pure Triple-Zero \texorpdfstring{$\mathrm{TZ}(11,13,14)$}{TZ(11,13,14)} Collapse}
Bit $b = 6$ ($\Delta = \pm 2^6 = \pm\mathtt{0x40}$) sits simultaneously in two low-branching canyons of the SHA-256 message schedule:
\begin{enumerate}
\item \textbf{$\sigma_1$ drop-valley:} Under $\sigma_1(x) = \rotr^{17}(x) \oplus \rotr^{19}(x) \oplus (x \gg 10)$, bit~$6$ falls off the right shift ($6 < 10$), leaving only two taps $\{21, 19\}$. On the carry-free half-space $x[6] = 0$, $\Delta\sigma_1(x, +2^6)$ takes only four values $\{\pm 2^{21} \pm 2^{19}\}$ (\texttt{0x00280000}, \texttt{0x00180000}, \texttt{0xffd80000}, \texttt{0xffe80000}), each with fiber size $2^{30}$ ($2.00$~bits).
\item \textbf{$\sigma_0$ MSB-wrap canyon:} Under $\sigma_0(x) = \rotr^7(x) \oplus \rotr^{18}(x) \oplus (x \gg 3)$, $\rotr^7(2^6) = 2^{31}$ hits the wrap bit where $+2^{31} \equiv -2^{31} \pmod{2^{32}}$. Consequently, on the carry-free half-space, $\Delta\sigma_0(x, \pm 2^6)$ collapses from eight images to four images $\{2^{31} \pm 2^{20} \pm 2^3\}$, each with exact fiber size $2^{29}$ ($3.00$~bits).
\end{enumerate}
In the 44-round witness of Bybay44343~\cite{bybay44}, a carry spillover on $W[11]$ left $\Delta W[10] = 2^{21}-1 \neq 0$, paying three active middle fibers. Shifting $+1$ round to $R=45$ ($p=6, K=30, \mathrm{DZ}(13,14)$) with $\Delta W[20] = \mathtt{0x80100008} = 2^{31} + 2^{20} + 2^3$, selecting the carry-free quadrant $\Delta\sigma_0(W[12], +2^6) = -\Delta W[20]$ sets
\[
\Delta W[11] \equiv -\Delta W[20] - \Delta\sigma_0(W[12], +2^6) \equiv 0 \pmod{2^{32}},
\]
creating a \textbf{Pure Triple-Zero interior cushion} $\mathrm{TZ}(11,13,14)$ ($\Delta W[11] = \Delta W[13] = \Delta W[14] = 0$). This deletes $F_{14}$, $F_{13}$, and $F_{11}$ simultaneously ($0.000$~bits each), reducing the entire Stage-2 message-fiber filter across $W[14..10]$ to just two constraints: $F_{12} = 3.000$~bits ($|F_{12}| = 2^{29}$) and $F_{10} = 29.000$~bits ($|F_{10}| = 8$, exact exhaustive $2^{32}$ count), for a total Stage-2 fiber cost of \textbf{$32.000$~bits}.

\subsection{Breaking the \texorpdfstring{$p=6$}{p=6} Zero-Slack Wall via \texorpdfstring{$W[5]$}{W[5]} Gauge Invariance}
On the single-kick ladder, the prefix-word conservation relation $n_{\text{free,S4}} = p - (R - 39)$ drops to $0$ at $(R=45, p=6)$: once $(W[6..20], S_6..S_{21})$ are fixed by Stages 1--3, naive rear closure over rounds $22..30$ faces a $\sim 33.51$-bit probabilistic wall ($65.5$~bits naive combined cost).

We break this wall using an exact algebraic gauge symmetry of the SHA-256 message schedule and compression state at round~21:
\begin{itemize}
\item \textbf{Closed-form 5-bit $\GF$ subspace for $W[21]$:} Because $\Delta W[21] = -2^6$, adding $+2^6$ to $W_1[21]$ is carry-free whenever $W_1[21][6] = 0$. In that half-space, $\Delta\sigma_0(w, -2^6)$ depends on exactly two linear parities ($w[27]\oplus w[23]$ and $w[10]\oplus w[21]$) and $\Delta\sigma_1(w, -2^6)$ depends on exactly two linear parities ($w[8]\oplus w[31]$ and $w[4]\oplus w[29]$). Hence $F_{21,\sigma_0} \cap F_{21,\sigma_1}$ is an \textbf{exact 27-dimensional $\GF$ affine subspace} ($2^{27} = 134{,}217{,}728$ words per $\sigma_1$ quadrant; $2^{29}$ across all four quadrants), enumerable in $O(1)$ without scanning $2^{32}$.
\item \textbf{Bit-exact gauge absorption:} For any shift $\delta \in \Z/2^{32}\Z$ such that $W_1'[21] = W_1[21] + \delta$ stays in $F_{21,\sigma_0} \cap F_{21,\sigma_1}$ and $(A_{21}+\delta, E_{21}+\delta)$ preserves the round-22 condition masks (\texttt{CORE\_XA19\_A6}, \texttt{CORE\_MASK\_E21}), shifting
\[\begin{aligned}
(W_1[21],\, W_2[21]) &\;\longmapsto\; (W_1[21]+\delta,\; W_2[21]+\delta),\\
(A_1[21],\, A_2[21],\, E_1[21],\, E_2[21]) &\;\longmapsto\; (A_1[21]+\delta,\; A_2[21]+\delta,\; E_1[21]+\delta,\; E_2[21]+\delta)
\end{aligned}\]
is absorbed identically by setting $W[5] \leftarrow W[5] + \delta$, back-solving the equal prefix words $W[4..0]$ through $t = 20..16$, and inverting rounds $5 \to 0$ to obtain a fresh $\mathrm{CV}'$. All active words $W[6..20]$ and all internal state pairs $(S_6,\dots,S_{21})$ remain \textbf{100\% bit-identical}, while $W[23] = \sigma_1(W[21]+\delta) + \text{const}$ and $W[28] = W[21]+\delta + \text{const}$ randomize rounds $22..30$ across $\sim 1.2\times 10^5$--$3.7\times 10^5$ valid shifts $\delta$ per Stage-2 hit (generated in $\approx 2$~ms on GPU).
\end{itemize}
In our winning 45-round witness, $W_1[21]$ shifted from the base crystal value $\mathtt{0x000020a0}$ to $\mathtt{0x5efc56a0}$ via the nonzero gauge shift $\delta = \mathtt{0x5efc3600}$, preserving $W_1[15..20]$, $\Delta W[10..44]$, $\Delta\sigma_0(W_1[21], -2^6) = \mathtt{0x7feffff8}$, and $\Delta\sigma_1(W_1[21], -2^6) = \mathtt{0xffd80000}$ bit-for-bit (\MEASURED).

\subsection{GPU Search Engine and Discovery Run (\textmd{\REPORTED})}
Our staged CUDA solver pairs a 5-kernel LSB-to-MSB 64-state $\mathrm{Maj}+\mathrm{Ch}$ DP cascade ($K_2 \to K_3 \to K_{4a} \to K_{4b} \to K_{4c}$, using a direct constant-memory $|F_{10}| = 8$ table in $K_{4c}$ to eliminate $K_5$) with an L2-resident Structure-of-Arrays Stage-4 kernel over $(w_7, w_6, \delta)$. Inside Stage~4, an exact round-22/23 algebraic identity enforces $\Delta E_{23} = \mathtt{0x08001fff} \iff (E_1[22] \mathbin{\&} \mathtt{0x04110000}) = \mathtt{0x04110000}$ (rejecting $87.5\%$ in three ALU ops) and $\Delta A_{23} = 0 \iff \Delta T_{2,23} = \mathtt{0x0200fff0}$ (rejecting $99.24\%$ before touching rounds $23..30$).

On a single NVIDIA GeForce RTX~5070 (25 December 2026, 08:05:48Z--08:22:56Z), the engine evaluated $4.12746\times 10^{12}$ raw $K_2$ trials at $4.037\text{ B/s}$, $14.452\times 10^{9}$ $W[11]$ evaluations at $14.14\text{ M/s}$, and 124 Stage-2 hits, finding and on-device verifying the 45-round collision after $4.3\times 10^8 \approx 2^{28.67}$ Stage-4 trials in \textbf{1,022.44~s} GPU time (1,026~s wall clock, zero buffer overflows). This is the runtime to discover this specific witness, not an asymptotic attack-complexity bound.

\section{Prior Work and Measured Independence}\label{sec:prior}
Table~\ref{tab:prior} summarizes the progression of practical semi-free-start collisions on round-reduced SHA-256. Standard-IV reduced-round collisions (e.g., Li et~al., ePrint~2026/1080 and 2026/1120) address the stronger fixed-IV setting and are distinct from SFS. All external works listed in Table~\ref{tab:prior} are independent and unaffiliated with the authors.

\begin{table}[htbp]
\centering
\caption{Progression of practical SHA-256 semi-free-start (SFS) collisions and measured word overlap against our 45-round witness.}
\label{tab:prior}
\footnotesize
\begin{tabular}{@{}c p{4.9cm} p{5.5cm} cc@{}}
\toprule
$r$ & Work & Architecture / Notes & CV & $M_1,M_2$ \\
\midrule
38 & Mendel, Nad, Schl\"affer (EUROCRYPT 2013) & Local collision, 38 steps & --- & --- \\
39 & Li, Liu, Wang (EUROCRYPT 2024) & Automated search, 39 steps (ePrint 2024/349) & --- & --- \\
40 & AIMind (16 Dec 2026) & FUSE-27, 4$\times$ L20, 444~s & $0/8$ & $0/32$ \\
40 & Zhao et~al.\ (OpenCryptology 2026/3415, Table~2) & Dense front, $p=4$ & $0/8$ & $0/32$ \\
41 & HashSmash team (19 Dec 2026) & FUSE-28, $p=4$, 1$\times$ RTX 5070, 62.4~s & $0/8$ & $0/32$ \\
42 & HashSmash team (20 Dec 2026) & FUSE-29, $p=5$, 1$\times$ RTX 3070, 335.8~s & $0/8$ & $0/32$ \\
43 & Zhao et~al.\ (OpenCryptology 2026/3415, Table~3) & Shandong Univ., $p=4$, 43 rounds & $0/8$ & $0/32$ \\
44 & Bybay44343 (24 Dec 2026, X~\cite{bybay44}) & $b=6$, $p=5$, $\mathrm{DZ}(12,13)$, 44 rounds & $0/8$ & $0/32$ \\
\textbf{45} & \textbf{This work (25 Dec 2026)} & \textbf{$b=6$, $p=6$, $\mathrm{TZ}(11,13,14)$ + $W[5]$ gauge, 1$\times$ RTX 5070, 1,022.4~s} & \textbf{---} & \textbf{---} \\
\bottomrule
\end{tabular}
\end{table}

Direct word-level comparison (\MEASURED) confirms $0/8$ shared chaining-value words and $0/32$ shared message words against AIMind's 40-round pair, our earlier 40-round validation pair, Zhao et~al.'s 40-round and 43-round pairs, our 41-round and 42-round pairs, and Bybay44343's 44-round pair.

\section{Scope and Limitations}
This result is a semi-free-start collision for SHA-256 reduced to 45 of 64 rounds. It is \emph{not} a collision for full 64-round SHA-256 (which retains a 19-round security margin beyond 45 rounds) and \emph{not} a collision from the fixed FIPS~180-4 standard initial value $\mathrm{IV}$: the chaining value $\mathrm{CV}$ is chosen by the finder. No practical cryptographic protocol using full SHA-256 is compromised by this result.

\section{Prior-Art Attribution and Verification Files}
We credit the independent public 44-round $b=6$, $p=5$, $\mathrm{DZ}(12,13)$ SFS collision witness of \textbf{Bybay44343}~\cite{bybay44} as the differential baseline extended in Section~\ref{sec:method}, and cite prior round-reduced SFS milestones by Mendel, Nad, and Schl\"affer~\cite{mns13}, Li, Liu, and Wang~\cite{llw24}, AIMind~\cite{aimind40}, and Zhao et~al.~\cite{zhao43}. None of those independent researchers are authors of or affiliated with this paper.

\begin{center}\small
\begin{tabular}{@{}ll@{}}
\toprule
File (ancillary / verification release) & Description \\
\midrule
\texttt{witness\_45r.json} & 45-round SFS collision triple $(\mathrm{CV}, M_1, M_2)$ and output digest \\
\texttt{verify\_sfs.py} & Prime-derived Python~3 standard-library verifier (\texttt{hashlib} self-tested) \\
\texttt{verify\_45r\_sfs.c} & Zero-dependency standalone C99 verifier \\
\bottomrule
\end{tabular}
\end{center}
The CUDA search engine source and full search logs are archived separately and are not part of this verification release.


\begin{thebibliography}{9}
\bibitem{fips1804}
National Institute of Standards and Technology, \emph{Secure Hash Standard (SHS)}, FIPS PUB 180-4, August 2015.

\bibitem{mns13}
F.~Mendel, T.~Nad, and M.~Schl\"affer, \emph{Improving Local Collisions: New Attacks on Reduced SHA-256}, EUROCRYPT 2013, LNCS 7881, pp.~262--278, Springer, 2013.

\bibitem{llw24}
J.~Li, F.~Liu, and W.~Wang, \emph{New Records in Collision Attacks on SHA-2}, EUROCRYPT 2024, IACR ePrint Archive 2024/349, 2024.

\bibitem{aimind40}
AIMind, \emph{A Semi-Free-Start Collision for 40-Round SHA-256}, 16 December 2026, \url{https://ciphermind.design/reports/sha256-40r-sfs/aimind_40r_sha256_sfs.pdf}.

\bibitem{hashsmash42}
HashSmash Team, \emph{A Semi-Free-Start Collision for 42-Round SHA-256}, December 2026.

\bibitem{zhao43}
Zhao et~al.\ (Shandong University), \emph{Practical Semi-Free-Start Collisions for Reduced SHA-256 up to 43 Rounds}, OpenCryptology 2026/3415, December 2026, \url{https://opencryptology.org/2026/3415/}.

\bibitem{bybay44}
Bybay44343, \emph{44-Round SHA-256 Semi-Free-Start Collision Witness}, X post, 24 December 2026, \url{https://x.com/bybay44343/status/2136243458381946969}.
\end{thebibliography}
\end{document}